\documentclass[reprint, amsmath, amssymb, aps]{revtex4-2}

\usepackage[colorlinks=true,urlcolor=blue]{hyperref}
\usepackage{graphicx}
\usepackage{xcolor}
\usepackage{comment}
\usepackage{dcolumn}
\usepackage{bm}
\usepackage{siunitx}
\usepackage[T1]{fontenc}

\newcommand{\CaB}{C\textit{a}B }

\begin{document}

\preprint{APS/123-QED}

\title{Cosmic \textit{axion} Background Search with a Tunable Spin-Based Sensor}

\author{Silvana Abi Mershed}
 \altaffiliation[Currently at ]{Institute for Quantum Optics and Quantum Information (IQOQI), Austrian Academy of Sciences - Vienna, Austria}
\author{Sinan Zop}
\author{Deniz Aybas}
\email{deniz.aybas@bilkent.edu.tr}
\affiliation{Department of Physics, Bilkent University, Ankara 06800, T\"urkiye}

\date{\today}

\begin{abstract}
Cosmic \textit{axion} Background (C\textit{a}B) is a relativistic broadband axion stream produced as a result of dark matter decaying or cosmic strings emission. A single axion detected on a spin-based sensor gives a sharp peak as magnetic field measurement, and many axions with different masses distributed across a broadband energy spectrum give effective oscillating magnetic fields in different directions, mimicking spin-projection noise and magnetic field jitters. The cosmological redshift from dark matter decay site gives \CaB a broadband stochastic nature that makes it unsuitable to search with current spin-based sensors, such as Global Network of Optical Magnetometers for Exotic physics searches (GNOME) optimized to low frequency event searches via correlation between stations across the globe. In this work, we suggest another paradigm where a locally operated optically pumped magnetometer (OPM) can map the \CaB spectrum through mixing the axion field induced oscillating electron electric dipole moment (EDM) down with an ambient oscillating electric field, and therefore reducing the signal frequency to a range where a zero-field OPM has optimized sensitivity. By sweeping the frequency of the electric field, or by scaling the number of OPMs up to an array, the experiment becomes sensitive to \CaB across a broad mass range. 
\end{abstract}

\maketitle

\section{\label{sec:intro} Introduction}

Many experiments are actively searching for the axion and axion-like particles (ALPs) in a wide mass range as candidates for the cold dark matter~\cite{Chadha2022}. The QCD axion is a hypothetical pseudoscalar particle proposed by Peccei and Quinn to solve the strong CP problem in quantum chromodynamics (QCD) \cite{peccei1977constraints, peccei1977cp}. Physics beyond the Standard Model (BSM) predicts three couplings for the axion: axion-electromagnetism coupling defined by Primakoff effect, axion gradient-spin coupling, and axion-gluon coupling~\cite{Marsh2017}. While axion gradient couples to particles with a nonzero spin (fermion or boson)~\cite{Fedderke2024, Smith2024}, axion-gluon coupling shows its effect only on the nuclear spin via oscillating the nucleon electric dipole moment (EDM)~\cite{Graham2013, Luzio2024}.
Due to Wigner-Eckart theorem, an oscillating EDM effectively results in an NMR-like Hamiltonian with an oscillating magnetic drive tilting and precessing the nuclear spins~\cite{Abel2017, Aybas2021,Sushkov2023}.

Experiments that perform precision measurement of electron spins typically search for the axion gradient, instead of the oscillating EDM~\cite{Jackson2023, Cong2025, Budker2022, Agrawal2024, Graham2018}. 
The Global Network of Optical Magnetometers for Exotic physics searches (GNOME) probes energy levels of internal hyperfine interaction between the nuclear spin and electron spin which are together sensitive to the axion gradient coupling to search for transient axion events, such topological defects or domain walls, using ultra-low noise optically pumped magnetometers (OPMs) optimized to work below a few kHz~\cite{Afach2018, Afach2023}. 
In addition to the axion induced nucleon EDM, there are theories for axion induced electron EDM in the presence of an electric field, either through derivative axion-electromagnetism coupling without a gluon~\cite{Hill2016, Smith2024}, or the axion-gluon coupling inducing oscillating nucleon EDM that causes electron EDM through molecular Coulomb potential, such as in the HfF$^+$ experiment~\cite{Roussy2021, Petrov2018}.

Axion dark matter haloscopes are currently searching for the non-relativistic axions and ALPs that are expected to form a galactic cold dark matter halo centered around Sagittarius A$^*$ or the Sun~\cite{Banerjee2020, Foster2018}.
In addition to the non-relativistic axion halo models, the Cosmic \textit{axion} Background (C\textit{a}B) predicts another particle $\chi$ that forms our galactic dark matter halo, and that $\chi$ decays into relativistic axions at any time~\cite{Dror2021}. 
These relativistic axions would appear with a broadened mass range due to cosmological redshift. 
Whereas the non-relativistic axion particles would result in a narrowband signal that could be searched for using tuned detectors and statistical methods of optimal filtering, \CaB would result in a broadband signal that can be searched for by using a broadband detector that maps the noise spectrum or by sweeping a tuned detector that samples from the noise spectrum.  

In this work, we describe a new experimental setup where \CaB induced electron EDM can be searched for by mapping spin noise level at different frequencies by scanning an oscillating electric field. An oscillating electric field mixes down \CaB signal to kHz frequencies that can be searched for by using an OPM, similar to a heterodyne detector. Once the electric field is turned off, the axion induced electron EDM will stop adding to the spin noise levels anymore, and this will be used as background measurement for comparison.

Instead of a global network of nearly-identical magnetometers searching for correlated events, such as GNOME, we propose a single magnetometer whose sensitive frequency is swept across a range, adding up to a localized broadband sensor, by scanning the oscillating electric field frequency to map out a broad spectrum.

\section{\label{sec:theory} Cosmic \textit{axion} Background}
Analogous to the Cosmic Microwave Background (CMB) or the Cosmic Neutrino Background (C$\nu$B), the \CaB consists of relic axion particles produced through mechanisms, two of which are the decay of another dark matter particle or radiation from cosmic strings~\cite{Dror2021}. 

In the first mechanism, a dark matter particle with mass $m_\chi$ (and Compton frequency $\omega_\chi = m_\chi c^2/\hbar$) can decay into two axion particles each with mass $m_a \leq m_\chi/2$. The mass of the axion is tied to its Compton frequency with $\omega_a = m_a c^2/\hbar$. QCD axion particles constituting cold dark matter can be described, in the classical field approximation by a non-relativistic, time and position field with $a(t,\vec{x}) = a_0 \cos(\omega_a t-\vec{k}\cdot\vec{x} + \varphi)$, where $\vec{k}$ is the wave vector, and $\varphi$ is the phase that stays coherent for up to $10^6$ oscillations~\cite{Graham2013}. On the other hand, \CaB due to $\chi \rightarrow aa$ decay may consist of relativistic axion particles with a broad distribution of energies, momenta and phases. The resulting field can be expressed as a superposition of many axion fields with randomly distributed properties with
\begin{align}
a (t,\vec{x}) = \sum_n a_n \cos(\omega_{a,n} t-\vec{k_n}\cdot\vec{x} + \varphi_n).
\label{eqn:axn}
\end{align}
Following their generation through dark matter decay, extragalactic axion particles experience cosmological redshift with
\begin{align}
\omega_{CaB} = \frac{\omega_\chi}{2} \, \frac{1}{1+z_{c}}
\end{align}
where $z_c \simeq H_o d / c$ is the cosmological redshift parameter. 

\begin{figure}[t]
    \centering
    \includegraphics[width=0.9\linewidth]{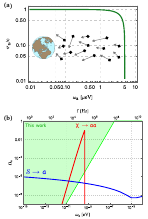}
    \caption{
    (a) Distribution axion particle speeds that decay with $\chi \rightarrow aa$ mechanism where dark matter mass is $m_\chi c^2 = 10 \mu\unit{eV}$. Axions with mass $m_a \ll m_\chi$ gain enough momentum to reach relativistic speeds.
    Inset shows relativistic axion particles originated from dark matter decay at different times and positions in space reaching Earth-based detectors.
    (b) Red line is energy spectrum $\Omega_a(\omega)$ of \CaB that decayed with $\chi \rightarrow aa$ mechanism from dark matter with mass $m_\chi = 10\,\text{neV}$, where the cosmological redshift broadens the spectrum.
    Blue line is \CaB that decayed from cosmic strings with $\mathcal{S} \rightarrow a$ mechanism for symmetry breaking scale of $f_a = 10^{15}\,\unit{GeV}$.
    Green shaded area is the projection of $\Omega_a$ calculated from sensitivity reach of this proposed work, parameters detailed in Section~\ref{sec:psd}. Top axis is the axion Compton frequency that the spin-based sensor is tuned to.}
    \label{fig:1}
\end{figure}

For an axion that decayed with $\chi \rightarrow aa$ mechanism, the total relativistic energy it gained from dark matter is related to its speed with
\begin{align}
E_a = \frac{m_\chi c^2}{2} = \frac{m_a c^2}{\sqrt{1-(v_a/c)^2}}
\end{align}
Therefore, the speed of an individual axion is related to masses of both itself and the dark matter particle. As seen in Fig.~\ref{fig:1}(a), axion particle with the mass $m_\chi/2$ is not relativistic, and forms a halo where it decayed. Axion particles with lower mass gain enough momentum to become relativistic, and can potentially reach Earth-based sensors from their decay point in space.

Dark matter decaying into relativistic axion particles leads to the spectrum~\cite{Dror2021}:
\begin{align}
\Omega_{\chi \rightarrow aa}(\omega) = \Omega_{\mathrm{DM}} \left(\frac{2 \omega}{\omega_\chi}\right)^2
\frac{e^{-(2\omega/\omega_\chi)t/\tau}}{\tau H(2\omega/\omega_\chi)} 
\Theta\left(\frac{\omega_\chi}{2} - \omega\right)
\label{eq:DM_spectrum}
\end{align}
The spectrum in Fig~\ref{fig:1} agrees with the plots in~\cite{Dror2021} and also with the Square Kilometer Array (SKA) radio telescope probing axion-electromagnetic interaction~\cite{Kar2023}.

In addition to the cosmological redshift described in~\cite{Dror2021}, due to the relative speed between the Earth-bound detector and the reference frame in which the axion spectrum is defined, the energy of the particle is Doppler shifted at the detector site, and it becomes
\begin{align}
\omega_{obs} &= \omega_{\CaB}\frac{1-(v_{\mathrm{lab}}/c)^2 \cos{\theta}}{\sqrt{1-(v_{\mathrm{lab}}/c)^2}}
\end{align}
where an Earth-based laboratory experiment has velocity $v_{\mathrm{lab}}$ that modulates between $220\,\unit{km/s}$ and $249\,\unit{km/s}$ over the course of a year, where the average ${\langle v_{\mathrm{lab}}\rangle\simeq 233\,\unit{km/s}}\ll c$ is our solar system's speed relative to the galactic frame of dark matter that sources the relativistic axions~\cite{Gramolin2022}. Since the relativistic axion can come from any direction, the $\theta$ angle between spin polarization and axion direction follows a uniform distribution. Therefore, a Doppler shift would just broaden the spectrum with a factor of $ v_{\mathrm{lab}}/c \approx 10^{-3}$.

In this first mechanism, by considering the two-body decay $\chi \rightarrow aa$, we focused on the simplest dark matter decay channel. Even though this mechanism can be subject to Bose enhancement, potentially leading to rapid dark matter depletion, it remains viable in models where the effective decay rate is sufficiently suppressed. Alternative mechanisms, such as the cascade decay $\chi \rightarrow \varphi\varphi \rightarrow aaaa$, have been proposed to mitigate this issue but generally produce broader axion energy spectra~\cite{ADMXnitta2023search}. In this work, the focus in the dark matter decay mechanism will be kept on the two-body decay as a minimal phenomenological benchmark.

In the second mechanism, axions can originate from topological defects formed during early universe phase transitions. Among the most important of these defects are cosmic strings that form when the Peccei-Quinn symmetry breaks after inflation~\cite{Kim2024, Cline2025}. As the Universe evolves, these strings oscillate, intersect, and decay, efficiently radiating axions across a broad frequency spectrum~\cite{gorghetto2018axions, gorghetto2020more, Dror2021}. Axion emission from cosmic strings, $\xi \rightarrow a$, is modeled using a power-law spectrum
\begin{align}
F(x)=\frac{q-1}{x_1} \,\,
\frac{(x_1/x)^q}{1-(x_1/x_2)^{q-1}} 
\end{align}
where $x_1$ and $x_2$ are the infrared and ultraviolet cutoffs respectively, and $x_1 < x < x_2$. From the best fit found in~\cite{gorghetto2020more}, the spectral index is 
\begin{align}
q(a)=0.51+0.053\ln\left(\frac{m_r}{H(a)}\right)
\end{align} 
where $m_r$ is the assumed radial mass mode. Accounting for the cosmological redshift, and integrating the axion emission over the evolution of string network, the present day axion spectrum from strings is
\begin{align}
\Omega_{\mathcal{S} \rightarrow a}(\omega)=
\frac{8\omega}{3M_{\rm Pl}^2}
\int^{a_d}\frac{da}{a}
\frac{\xi(a)\mu_{\rm eff}(a)}{H(a)}
\frac{\rho_{\rm SM}(a)}{\rho_c}
a^3
F\left(\frac{\omega}{H(a)a}\right)
\label{eq:cosmic_string_spectrum}
\end{align}
where $M_{\rm Pl}$ is the reduced Plank mass, and $a_d$ is the scaling factor at which axion production is terminated~\cite{Dror2021}. Strings emitting axions is represented with $\mathcal{S} \rightarrow a$. The quantities $\xi(a)$ and $\mu_{\rm eff}(a)$ represent the dimensionless string network density and effective string tension respectively, while $H(a)$ is the Hubble expansion rate. Furthermore, the energy density of the Standard model is denoted by $\rho_{SM} (a)$ and the critical energy density is denoted by $\rho_{c}$. 
%The function $F\left(\frac{\omega}{H(a)a}\right)$ describes the instantaneous power-law emission spectrum.

Both \CaB spectra, one representing axion from the two-body dark matter decay $\chi \rightarrow aa$ and one representing the axion radiated from cosmic strings $\mathcal{S} \rightarrow a$, are plotted in Fig~\ref{fig:1}(b) as a function of the axion frequency $\omega_a$. Both axion generation mechanisms result in \CaB spectra within the radio-frequency range. In this work, we propose a setup sensitive to C\textit{a}B, as well as the non-relativistic dark matter halo axion and ALPs.

\section{\label{sec:sensor} Spin-Based Sensor}

\begin{figure}[t]
    \centering  
    \includegraphics[width=0.9\linewidth]{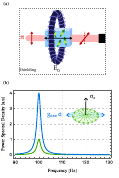}
    \caption{
    (a) To search for the axion-electron EDM coupling, an optically pumped magnetometer (OPM) with alkali atoms (drawn with green circles) in a vapor cell is used. A linearly polarized ($\pi$) pump-probe beam is sent to the vapor cell containing alkali metal atoms and then enters a polarizer and a photodetector (black box). A toroidal solenoid (purple) generates a toroidal magnetic field along the core of toroid, and a poloidal electric field $E_0$ along the bore axis of the toroid. This oscillating electric field (black arrow) has polarization orthogonal to the linear laser polarization. Any spin precession caused by axion interaction is projected upon the polarization angle of $\pi$-beam. This OPM can be scaled up to an array of a dozen OPMs to be sensitive to \CaB, and map its broadband spectrum. All parts inside an electromagnetic shield (gray dashed lines). 
    (b) Spin projection noise (green curve) and \CaB signal added (blue curve) due to the axion-electron EDM coupling. Signal at radio-frequencies is mixed down with an electric field so that $\omega_a - \omega = 100\,\unit{Hz}$, with the Lorentzian bandwidth set by spin coherence time $T_2 \sim 1 \,\unit{s}$. Inset shows \CaB signal (blue) alongside probe beam direction added to the spin-projected noise spectrum (green).}
    \label{fig:2}
\end{figure}

In a spin-based sensor, broadly distributed \CaB interaction changes the noise spectrum.
If the experiment is sensitive to the electron EDM, \CaB adds to the spectral noise only if the electric field is turned on. 
In such a setup, it is possible to detect \CaB by comparing the noise level when electric field is on versus off.
The interaction is defined with
\begin{align}
    H (t) = g_{aee} a \vec \sigma \cdot \vec E (t)
\end{align}
where the axion $a(t) = a_0\cos{(\omega_a t)}$, and the electric field $\vec{E} (t) = \vec{E}_0 \cos{(\omega_e t)}$ are both oscillatory. Therefore,
\begin{align}
    H (t) &= (g_{aee} a_0) \vec \sigma  \cdot \vec{E}_0 \,\cos{(\omega_a t)} \cos{(\omega_e t)}
    \label{eqn:edm}
\end{align}
where the isotropic $\vec{k_n}$ is omitted from the \CaB field oscillation, as we are not focusing on the axion-gradient coupling. Electric field and axion field mix to a high $(\omega_a+\omega_e)$ frequency and a low $(\omega_a-\omega_e)$ frequency with $2\cos{(\omega_a t)} \cos{(\omega_e t)} = \cos{((\omega_a-\omega_e)t)}+ \cos{((\omega_a+\omega_e)t)}$.
When using an OPM, high frequency oscillation will not couple to the spins, unless Larmor frequency is set so. In the absence of a static magnetic field, which would cause an electron to have nonzero Larmor frequency, we can omit the high frequency term. The total interaction Hamiltonian becomes
\begin{align}
H (t) &= \frac{1}{2} (g_{aee} a_0) \vec\sigma \cdot \vec{E}_0 \cos{[(\omega_a-\omega) t]}
\label{eqn:H}
\end{align}
If $E_0 \neq 0$ in a spin-projection noise (SPN)~\cite{Aybas2021b} limited sensor, \CaB spectrum adds to the Lorentzian lineshape as shown in Fig.~\ref{fig:2}(b). If $E_0 = 0$, the electric field is turned off, and we should stop seeing any \CaB induced background noise added to the SPN Lorentzian spectrum. 

In addition to the ability to turn on or off axion sensitivity, using electric field has the advantage of mixing lowering down the sensitive frequency to a region where OPMs are optimized. OPMs are not SPN-limited at radio-frequencies, however they can be almost SPN-limited below kHz frequencies~\cite{Dang2010}. 

The proposed setup is shown in Fig.~\ref{fig:2}(a).
A toroidal solenoid magnet can apply radio-frequency electric field in the same direction as the propagation direction of the linearly polarized laser beam, which pumps the atomic spin alignment and probes it changing due to axion field. Considering equations~\eqref{eqn:axn} and~\eqref{eqn:edm}, components of the stochastic \CaB field that oscillate at or nearby the applied radio-frequency electric field add energy to the atom and increase the spin noise level. Spin states are projected on the polarization angle of linearly polarized laser beam through Hanle effect, also potentially adding photon shot noise (PSN) to the measurement. SPN and PSN together result in the standard quantum limit (SQL)~\cite{Troullinou2021, Mouloudakis2026}. In practice, an OPM has reached SPN levels in a $27$ mm$^3$ cell operating around room temperature with rubidium-87~\cite{Liou2026}, or in a $10$ cm$^3$ cell with caesium~\cite{Wasilewski2010}.

To extend the setup to higher frequencies, a dual ridged horn antenna (far-field and broadband operation between $\approx7-70$ GHz) can be used apply microwave-frequency electric field in the same direction as the propagation direction of a circularly polarized pump laser beam, which aligns the atomic spin in a Bell-Bloom type OPM. If rubidium-87 is used as the alkali atom species, this scheme can also work for axion Compton frequencies well above 6.8~GHz (ground level hyperfine-structure $5^2\text{S}_{1/2}$ $F = 1 \rightarrow F = 2$ transition) and well below 7.1~THz (excited level $5 ^2 \text{P}$ fine-structure splitting). Outside this regime, and above 100~MHz, the magnetic field from the transverse magnetic (TM) mode of the horn antenna might induce a transition between the atomic energy levels. Nonuniform electric field distribution across the vapor cell's shape modulates the noise spectrum induced by \CaB with the field distribution. Microwave frequency of $50$ GHz limits the experiment size to about $3$ mm and a volume of $27$ mm$^3$. 

In addition to the proposed scheme, it is also possible to search for \CaB through axion gradient-spin coupling by performing electron spin resonance (ESR) in the Paschen-Back regime if a large static magnetic field $B_0$ is applied and leads the interaction term for the electron spin, making it sensitive to external oscillating magnetic perturbations at GHz frequencies. The gradient coupling term (also referred to as the ``axion wind'') is
\begin{align}
    H (t) &= g_{aee} \vec\nabla a \cdot \vec \sigma = (g_{aee} a_0) (\hbar \omega_a) \frac{\vec v}{c}\cdot \vec \sigma \,\cos{\omega_a t}
\end{align}
The particles that make up \CaB are relativistic, therefore gradient coupling is more pronounced compared to the standard halo model where particles have virial velocities. By turning static magnetic field on or off, one can make the experiment sensitive or insensitive to \CaB induced noise, and by scanning the static magnetic field, one can map out the spin noise level. However, the OPMs in high field Paschen-Back regime are not as sensitive as they are in low to zero field~\cite{Budker2007, Weller2012, Zentile2014}, and our proposed method uses magnetometers in low to zero fields which leads to SPN-limited sensitivity.

\section{\label{sec:psd} Spectral density of sensor response}

In equation~\eqref{eqn:H}, an effective magnetic field ${\tilde{B}=g_{aee} a_0 E_0/2}$ induced due to both axion and electric fields being present, acts on the spins. In an OPM operating at the zero-field regime, magnetic field tilts the laser polarization linearly, therefore the signal power spectral density is 
\begin{align}
S_a = \frac{\pi T_2}{2}\tilde{B}^2
\end{align}
where $T_2$ is the coherence time of the OPM. As a benchmark, in a SPN-limited $27~\text{mm}^3$ cell operating around room temperature with rubidium-87, the noise spectral density was recently measured at ${S_n=11\,\text{fT}/\sqrt{\text{Hz}}}$~\cite{Liou2026}. The relativistic axion density is ${\rho_a=a_0^2\omega_a^2/2}$, and therefore, our projection in natural units ($\hbar=c=1$) of the cosmological density parameter measured in our narrowband Hanle OPM is ${\Omega_a=\rho_a/\rho_c}$ is 
\begin{align}
\Omega_a = \frac{4}{\,\pi T_2\rho_c\,} \,\, \frac{\omega_a^2}{\,g_{aee}^2 \, E_0^2\,} \,\, S_n
\end{align}
where ${\rho_c\approx10^{-47}\,\text{GeV}^4}$ is the critical density of the universe to stay spatially flat. 
For ${E_0\approx10^{-18}\,\text{GeV}^2}$ from a toroidal coil with 10k turns around a cm diameter running ${100\,\text{A}}$ current at ${10\,\text{MHz}}$ frequency,
for ${T_2\approx1\,\text{s}}$,
and using axion-electron coupling ${g_{aee}\approx10^{-5}}$ currently limited by the electron g-2 experiment~\cite{Yan2019}, $\Omega_a$ projection of our proposed experiment is calculated as the green shaded area in Fig.~\ref{fig:1}(b).

\section{\label{sec:concl} Conclusion}

Axion as a dark matter candidate is actively probed by a number of spin-based sensors~\cite{Aybas2021, Afach2018, Agrawal2024, Abel2017, Graham2018}. Tunable narrowband high-Q resonators sensitive to axion-electromagnetism coupling within 1~GHz to 25~GHz axion Compton frequency range have already been repurposed to search for a \CaB signal~\cite{Semertzidis2022, Chung2026}. We described a new method to search for spin couplings of \CaB with a switch control and within a broadband Hz to MHz, and even to GHz, frequency range using spin-based sensors. Similar to a heterodyne detection, axion field oscillation is mixed down to DC with the frequency of the electric field. This method can be applied to searching for the axion and the ALPs, in addition to the C\textit{a}B, as well.

\begin{acknowledgments} 
This work and the authors have been supported by the Scientific and Technological Research Council of Türkiye (TÜBİTAK) 2232-B International Fellowship for Early Stage Researchers Programme (Grant No. 122C341), and by the European Cooperation in Science and Technology (COST) Action within the project COSMIC WISPers (Grant No. CA21106). The authors thank Nick Rodd and Jeff Dror for sharing the code to calculate cosmic string decay to axions, corrected from~\cite{Dror2021}.
\end{acknowledgments}

\providecommand{\noopsort}[1]{}\providecommand{\singleletter}[1]{#1}%

\end{document}